\documentclass[pdflatex, sn-vancouver-num]{sn-jnl}

\usepackage{multirow}%
\usepackage{amsmath,amssymb,amsfonts}%
\usepackage{amsthm}%
\usepackage{mathrsfs}%
\usepackage[title]{appendix}%
\usepackage{xcolor}%
\usepackage{textcomp}%
\usepackage{manyfoot}%
\usepackage{booktabs}%
\usepackage{algorithm}%
\usepackage{algorithmicx}%
\usepackage{algpseudocode}%
\usepackage{listings}%
\usepackage{bm}
\usepackage{comment}%
\graphicspath{ {./images/} }
\usepackage{booktabs,tabularx,array}

\newcommand{\beq}{\begin{eqnarray}}
\newcommand{\eeq}{\end{eqnarray}}

\theoremstyle{thmstyleone}%
\theoremstyle{thmstyletwo}%

\theoremstyle{thmstylethree}%

\begin{document}

\title[Article Title]{Impact of zero terminal SNR and $v$-prediction
on conditional 3D diffusion models trained with limited data
for dose prediction in intensity-modulated radiotherapy}

\author[1]{\fnm{Ryohei} \sur{Okita}}

\author*[1]{\fnm{Sho} \sur{Ozaki}}\email{sho.ozaki@hirosaki-u.ac.jp}

\author[2]{\fnm{Hideki} \sur{Obara}}

\author[3]{\fnm{Masahiko} \sur{Aoki}}

\affil[1]{\orgdiv{Graduate School of Science and Technology}, \orgname{Hirosaki University}, \orgaddress{\street{3 Bunkyo}, \city{Hirosaki}, \postcode{0368561}, \state{Aomori}, \country{Japan}}}

\affil[2]{\orgdiv{Department of Radiology, Division of Medical Technology}, \orgname{Hirosaki University School of Medicine and Hospital}, \orgaddress{\street{53 Hon-cho}, \city{Hirosaki}, \postcode{0368563}, \state{Aomori}, \country{Japan}}}

\affil[3]{\orgdiv{Department of Radiation Oncology}, \orgname{Hirosaki University}, \orgaddress{\street{5 Zaifu}, \city{Hirosaki}, \postcode{0368562}, \state{Aomori}, \country{Japan}}}

\abstract{Although diffusion models have shown promise for
dose prediction in radiotherapy, training conditional
three-dimensional (3D) diffusion models with limited data
remains challenging.
Overcoming this challenge is particularly important for
rare cancers and treatment sites with relatively few
clinical cases.
To this end, we investigated the impact of zero terminal
signal-to-noise ratio (SNR) and $v$-prediction on conditional
3D diffusion models trained with limited data for dose
prediction in intensity-modulated radiotherapy, focusing
on volumetric modulated arc therapy (VMAT).
Data from 108 prostate cancer patients were used, with 100
for training and eight for testing.
We evaluated 2D and 3D diffusion models, with 3D conditional
generative adversarial networks included for comparison.
All models used either CT images alone or CT images combined
with radiotherapy structure information (CTRS).
The baseline 3D diffusion models exhibited severely degraded
prediction accuracy, with mean peak signal-to-noise ratio
(PSNR) values of only 7--9~dB.
In an ablation study, $v$-prediction alone increased
mean PSNR for the 3D diffusion model with CTRS from 7.06
to 27.76~dB.
Enforcing zero terminal SNR further increased it to 28.61~dB.
Notably, $v$-prediction improved dose estimation even during
the early stages of reverse diffusion, when the SNR was low.
These effects were less pronounced in the 2D models.
The modified 3D diffusion model with CTRS achieved the best
mean image quality metrics and substantially reduced
dose-volume histogram errors.
These findings demonstrate the feasibility of voxel-space
3D diffusion-based dose prediction with limited training data
and highlight the importance of prediction parameterization
and noise scheduling.}


\maketitle

\section{Introduction}

Volumetric modulated arc therapy (VMAT)~\cite{otto2008vmat} is a form
of intensity-modulated radiotherapy (IMRT) in which beam intensity
varies as the gantry rotates. This flexibility allows planners to
concentrate the prescribed dose in the planning target volume (PTV)
while limiting doses to organs at risk (OARs). However, the dose
distribution achievable for an individual patient is difficult to
anticipate. Planners often adjust optimization parameters repeatedly
to meet dose constraints, making planning time-consuming and dependent
on experience. A dose distribution predicted from planning computed
tomography (CT) images and contours of the PTV and OARs could provide
a patient-specific planning goal and reduce the need for repeated
optimization.

Deep learning approaches to dose prediction often treat the task as
image-to-image translation. Methods based on convolutional neural
networks and generative adversarial networks (GANs) include
DoseNet~\cite{kearney2018dosenet}, DoseGAN~\cite{kearney2020dosegan},
MCGAN~\cite{zhan2022mcgan}, and C3D~\cite{liu2021c3d}.
A widely used framework for image-to-image translation is
pix2pix~\cite{isola2017pix2pix}, a conditional GAN (CGAN).

More recently, Feng et al. proposed DiffDP~\cite{feng2023diffdp},
a diffusion model for dose prediction. Other diffusion models
explicitly incorporate spatial information about patient anatomy.
For example, DoseDiff~\cite{zhang2024dosediff} uses distances to
targets and OARs as additional conditioning information.
For lung cancer dose prediction, Diff-Seg3D~\cite{cobilean2026diffseg3d}
predicts individual two-dimensional (2D) slices using features
extracted from the entire three-dimensional (3D) CT volume and
features supplied by a pretrained segmentation model.

Recent 3D diffusion models process entire volumes in a compressed
latent space. ADDiff-Dose~\cite{xie2025addiffdose} uses a variational
autoencoder to reduce the spatial dimensions of an input volume from
$96 \times 128 \times 144$ to $6 \times 8 \times 9$.
DiffKT3D~\cite{wang2026diffkt3d} also performs diffusion in latent
space and uses a pretrained video generation model.
Such compression may obscure spatial relationships between anatomical
structures that are important for dose prediction.

Both studies on 3D diffusion-based dose prediction used datasets comprising thousands of cases or treatment
plans. At a single institution, however, far fewer plans may be
available for a given treatment site and protocol. This limitation
is particularly relevant for rare cancers and for treatment sites
with low patient volumes. Even for common cancers,
few plans may reflect current practice immediately after a change
in the treatment planning protocol.
Training on small datasets could therefore allow institutions to
develop dose prediction models tailored to their current protocols.

In this study, we investigated whether a conditional 3D
diffusion model trained from scratch using data from only
100 patients could predict dose distributions directly in
voxel space for prostate VMAT.
The baseline 3D diffusion models produced severely degraded
dose distributions.
We hypothesized that the mismatch between training and
inference associated with a nonzero terminal signal-to-noise
ratio (SNR) might contribute to this failure.
Following Lin et al.~\cite{lin2024zeroterminalsnr},
we introduced zero terminal SNR rescaling, $v$-prediction,
and trailing timestep spacing.
These modifications substantially improved prediction
accuracy in the 3D diffusion models, whereas their effects
on the 2D models were modest.
An ablation study revealed that $v$-prediction accounted
for most of the improvement, with zero terminal SNR
providing an additional benefit.
Furthermore, we examined dose estimates throughout the
reverse diffusion process and found that $v$-prediction
improved dose estimation even at the early stages,
where the SNR was low.

\section{Materials and Methods}

\subsection{Models}

\begin{figure}[!t]
    \centering
    \begin{minipage}{1.0\hsize}
    \includegraphics[width=1.0\linewidth]{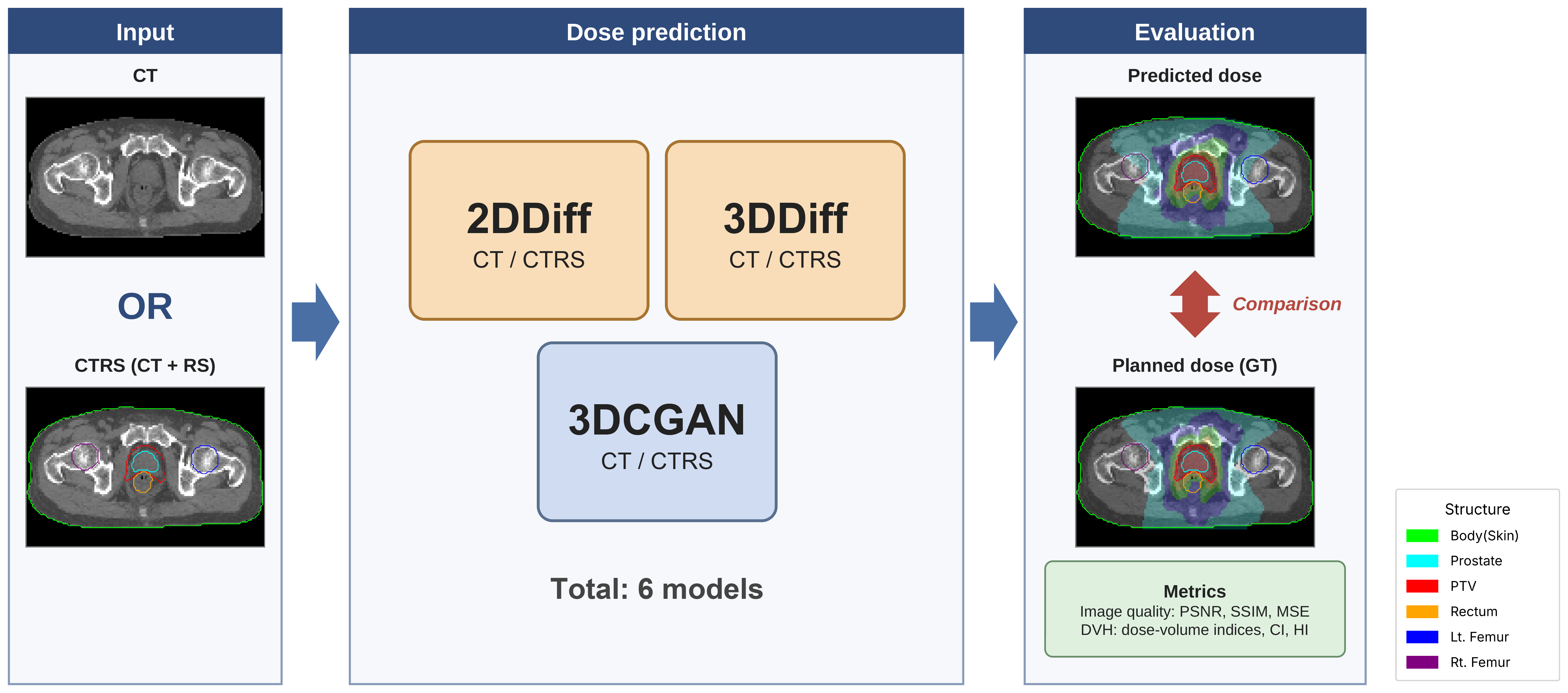}
     \caption{Overview of the study workflow, including model inputs, dose prediction by the six models, and evaluation.
    \label{Fig: Overview of the study} }
    \end{minipage}
\end{figure}

We evaluated 2D and 3D diffusion models and included a 3D CGAN
for comparison. Each architecture was trained with two input types,
yielding six models in total (Fig.~\ref{Fig: Overview of the study}).
The inputs were CT images alone (CT) or CT images combined with
binary masks of radiotherapy structures (CTRS). The eight radiotherapy
structures (RS) were the body, bladder, rectum, right and left femurs,
seminal vesicles, prostate, and PTV.
The 3D models predicted the entire dose volume for each patient,
whereas the 2D models predicted dose distributions independently
for individual axial slices.
We adapted the CGAN code of Kaji and Kida~\cite{kaji2019imagetranslation},
based on pix2pix~\cite{isola2017pix2pix}, to our dataset.
Model names indicate dimensionality, architecture, and input type.
For example, 3DDiff with CTRS denotes the 3D diffusion model
using CT images and RS masks.

\subsection{Diffusion models}
\label{sec:diffusion-models}

\subsubsection{Forward and reverse diffusion processes}
\label{sec:forward-reverse-diffusion}

In this study, we adopted the denoising diffusion probabilistic model
(DDPM)~\cite{ho2020ddpm} for dose prediction.
In the forward process, Gaussian noise is gradually added
to the original dose distribution $\boldsymbol{x}_0$ over
$T$ timesteps.
The noise variance schedule $\{\beta_t\}_{t=1}^{T}$ determines
the transition at each timestep as follows.
\begin{equation}
q(\boldsymbol{x}_t \mid \boldsymbol{x}_{t-1})
=
\mathcal{N}\!\left(
    \boldsymbol{x}_t;
    \sqrt{1-\beta_t}\,\boldsymbol{x}_{t-1},
    \beta_t\boldsymbol{I}
\right).
\label{eq:ddpm-forward}
\end{equation}
Let $\alpha_t=1-\beta_t$ and
$\bar{\alpha}_t=\prod_{s=1}^{t}\alpha_s$.
We can sample the noisy dose distribution $\boldsymbol{x}_t$
directly from $\boldsymbol{x}_0$ at any timestep $t$ using
\begin{equation}
\boldsymbol{x}_t
=
\sqrt{\bar{\alpha}_t}\,\boldsymbol{x}_0
+
\sqrt{1-\bar{\alpha}_t}\,\boldsymbol{\epsilon},
\qquad
\boldsymbol{\epsilon}\sim
\mathcal{N}(\boldsymbol{0},\boldsymbol{I}).
\label{eq:ddpm-marginal}
\end{equation}
Equation~\eqref{eq:ddpm-marginal} shows that a small fraction of
the original dose signal remains in $\boldsymbol{x}_T$ when
$\bar{\alpha}_T$ is small but positive. When $\bar{\alpha}_T=0$,
$\boldsymbol{x}_T$ consists entirely of Gaussian noise.

\begin{figure}[!t]
    \centering
    \begin{minipage}{1.0\hsize}
    \includegraphics[width=1.0\linewidth]{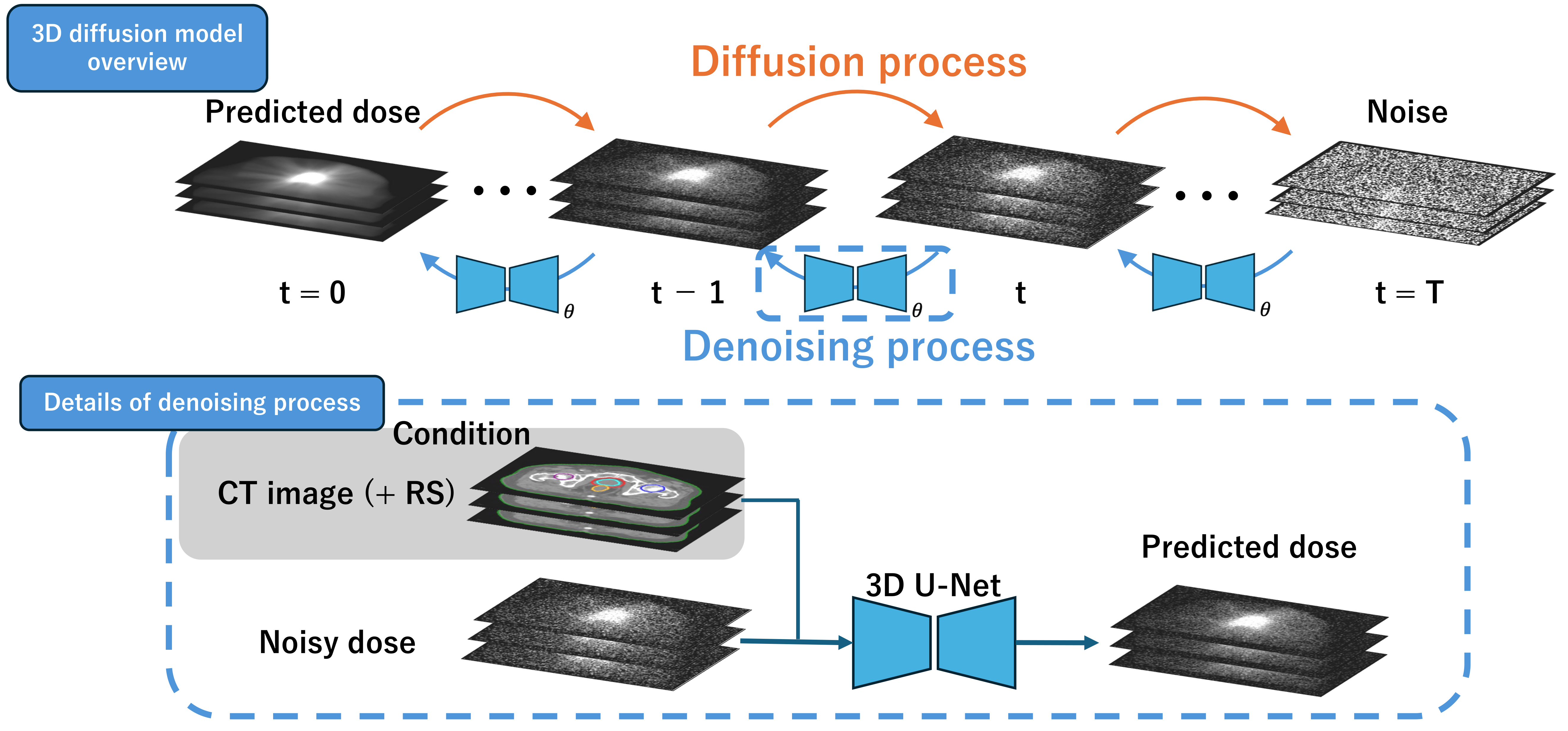}
     \caption{Overview of the conditional diffusion model for dose prediction in the case of 3D.
    \label{fig:diffusion-process} }
    \end{minipage}
\end{figure}

In the reverse process, a U-Net parameterizes the conditional
transition distribution
$p_\theta(\boldsymbol{x}_{t-1}\mid\boldsymbol{x}_t,\boldsymbol{c})$,
where $\boldsymbol{c}$ denotes the conditioning information
(CT or CTRS).
Figure~\ref{fig:diffusion-process} illustrates the forward
and reverse processes for the 3D diffusion model.

\subsubsection{Training and sampling}
\label{sec:diffusion-training-sampling}

In the baseline configuration, we trained a
U-Net~\cite{ronneberger2015unet} to predict the noise
$\boldsymbol{\epsilon}$ added in Eq.~\eqref{eq:ddpm-marginal}.
We concatenated $\boldsymbol{x}_t$ and $\boldsymbol{c}$ along the channel dimension and minimized the noise prediction
loss~\cite{ho2020ddpm}
\begin{equation}
\mathcal{L}_{\mathrm{DM}}(\theta)
=
\mathbb{E}_{t,\boldsymbol{\epsilon},(\boldsymbol{x}_0,\boldsymbol{c})}
\left[
    \left\|
        \boldsymbol{\epsilon}
        -\boldsymbol{\epsilon}_\theta(
            \boldsymbol{x}_t,t,\boldsymbol{c})
    \right\|_2^2
\right],
\label{eq:ddpm-loss}
\end{equation}
where $\boldsymbol{\epsilon}_\theta$ denotes the predicted noise.
We sampled $(\boldsymbol{x}_0,\boldsymbol{c})$ jointly from the
empirical data distribution $P_{\mathrm{data}}$ and independently
drew $t$ uniformly from $\{1,\ldots,T\}$ and
$\boldsymbol{\epsilon}$ from $\mathcal{N}(\boldsymbol{0},\boldsymbol{I})$.

Starting from $\boldsymbol{x}_T\sim\mathcal{N}(\boldsymbol{0},\boldsymbol{I})$,
we sampled $\boldsymbol{x}_{t-1}$ for $t=T,\ldots,1$ using
the DDPM update~\cite{ho2020ddpm}
\begin{equation}
\boldsymbol{x}_{t-1}
=
\frac{1}{\sqrt{\alpha_t}}
\left(
    \boldsymbol{x}_t
    -\frac{\beta_t}{\sqrt{1-\bar{\alpha}_t}}
    \boldsymbol{\epsilon}_\theta(\boldsymbol{x}_t,t,\boldsymbol{c})
\right)
+\sigma_t\boldsymbol{z},
\label{eq:ddpm-update}
\end{equation}
where $\sigma_t^2=\beta_t(1-\bar{\alpha}_{t-1})/(1-\bar{\alpha}_t)$
and $\bar{\alpha}_0=1$. We drew independent standard Gaussian
noise $\boldsymbol{z}$ at each step except at $t=1$, when we set
$\boldsymbol{z}=\boldsymbol{0}$.
The resulting sample at $t=0$ was used as the final
predicted dose distribution $\hat{\boldsymbol{d}}$.

In addition, an estimate of the original dose distribution,
$\hat{\boldsymbol{x}}_0^{(t)}$, can be obtained at each
timestep $t$ during reverse diffusion.
Solving Eq.~\eqref{eq:ddpm-marginal} for $\boldsymbol{x}_0$
and substituting the predicted noise gives
\begin{equation}
\hat{\boldsymbol{x}}_0^{(t)}
=
\frac{
    \boldsymbol{x}_t
    -\sqrt{1-\bar{\alpha}_t}\,
    \boldsymbol{\epsilon}_\theta(\boldsymbol{x}_t,t,\boldsymbol{c})
}{
    \sqrt{\bar{\alpha}_t}
}.
\label{eq:x0-eps}
\end{equation}
For the zero terminal SNR schedule in Section~\ref{sec:noise-schedule},
$\alpha_T=\bar{\alpha}_T=0$, so both Eqs.~\eqref{eq:ddpm-update}
and~\eqref{eq:x0-eps} are undefined at $t=T$.

\subsubsection{Two-dimensional diffusion model}
\label{subsubsec: Two-dimensional diffusion model}

We implemented the 2D U-Net using the \texttt{UNet2DModel}
class in Diffusers~\cite{vonplaten2022diffusers}.
Including the noisy dose channel, the network received two input
channels for CT and ten for CTRS.

The six encoder stages had 128, 128, 256, 256, 512, and 512 channels,
respectively, with two residual blocks per stage.
Each block comprised a shortcut connection and two successive sequences
of group normalization~\cite{wu2018groupnorm}, SiLU activation, and
convolution. A multilayer perceptron mapped 128-dimensional sinusoidal
timestep embeddings to 512 dimensions. Each residual block projected
the embedding to its output channel count and added it to the output
of the first convolution.

Each decoder stage used three residual blocks and concatenated
features from the corresponding encoder stage via skip connections.
We restricted self-attention~\cite{vaswani2017attention} to the
$8\times8$ encoder and decoder stages and the bottleneck.
Each attention module used 64 heads with eight dimensions per head.

\begin{figure}[!t]
    \centering
    \begin{minipage}{1.0\hsize}
    \includegraphics[width=1.0\linewidth]{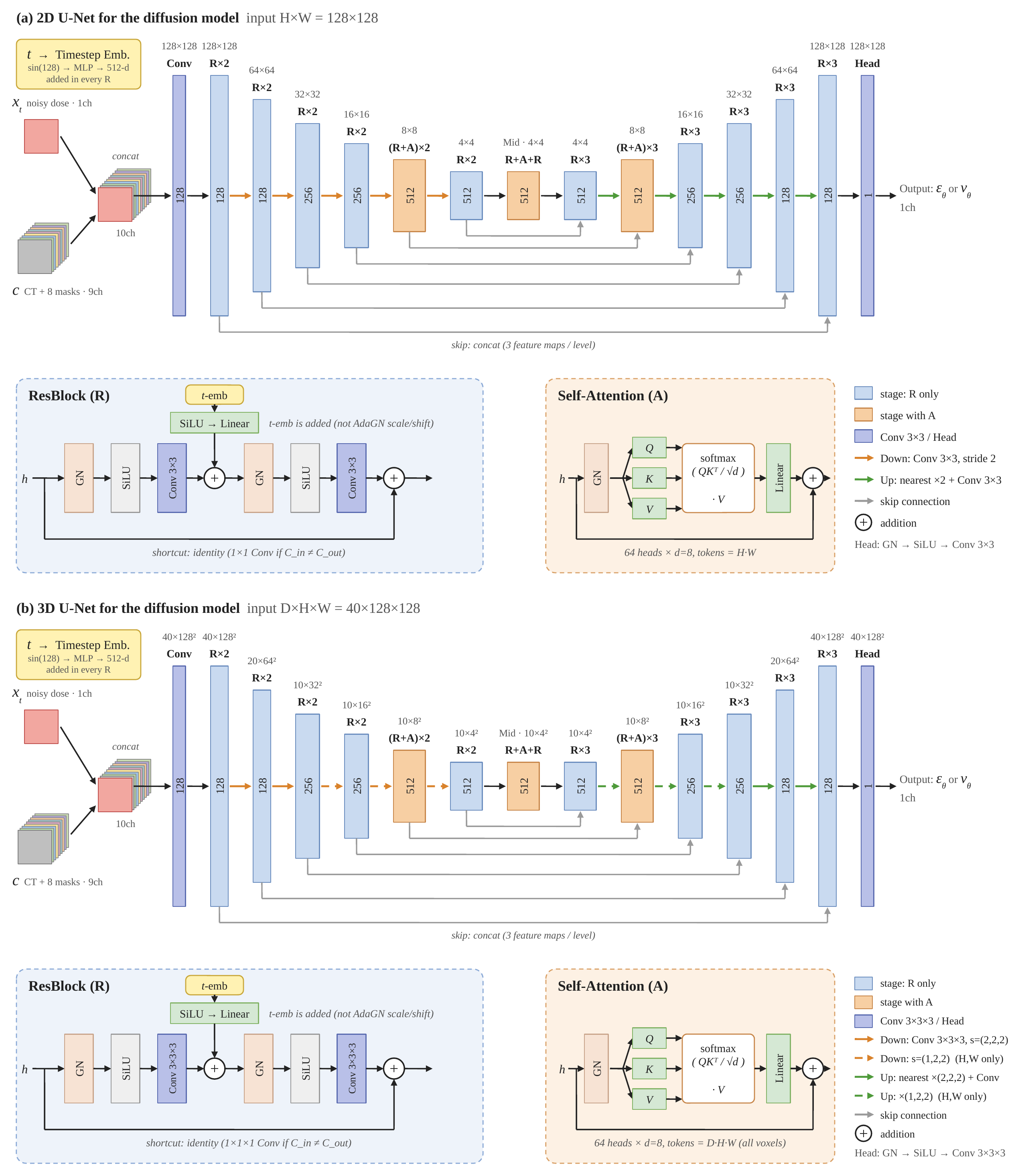}
     \caption{U-Net architectures for the (a) 2D and (b) 3D diffusion
models. The 2D model processes individual axial slices, whereas
the 3D model processes the entire volume using 3D convolutions.
    \label{Fig: Architecture of the diffusion U-Net} }
    \end{minipage}
\end{figure}

For volumetric evaluation, we stacked the predicted $128\times128$
axial slices in their original order.
The 2D U-Net shown in
Fig.~\ref{Fig: Architecture of the diffusion U-Net}a
contained approximately 110 million trainable parameters.

\subsubsection{ Three-dimensional diffusion model}
\label{subsubsec: Three-dimensional diffusion model}

The 3D U-Net available in Diffusers employs a pseudo-3D
(2+1)D architecture that processes the through-plane dimension
using one-dimensional convolutions and attention.
To capture spatial relationships in all three dimensions,
we implemented a fully 3D U-Net based on the residual blocks,
attention mechanisms, and timestep embeddings used in Diffusers,
replacing the 2D convolutions in the residual blocks with
$3\times3\times3$ convolutions.

Each downsampling step halved both in-plane dimensions.
Only the first two steps reduced the through-plane dimension
($40\to20\to10$). We applied self-attention only at the fifth
resolution level ($10\times8\times8$) and in the bottleneck,
treating each voxel in the feature maps as a token.

Both forward and reverse diffusion operated directly in voxel
space without latent-space compression.
The 3D U-Net shown in
Fig.~\ref{Fig: Architecture of the diffusion U-Net}b
contained approximately 310 million trainable parameters,
about 2.8 times as many as the 2D U-Net.

\subsection{Modifications to address the nonzero terminal SNR}
\label{sec:noise-schedule}

Lin et al.~\cite{lin2024zeroterminalsnr} reported that a nonzero
terminal SNR can bias the mean brightness of images generated by
text-to-image diffusion models. During training, the noisy input
at $t=T$ retains a small component of the original signal, whereas
inference starts from pure Gaussian noise. We investigated whether
the modifications proposed to address this mismatch could improve
dose prediction.

In Eq.~\eqref{eq:ddpm-marginal}, $\sqrt{\bar{\alpha}_t}$ and
$\sqrt{1-\bar{\alpha}_t}$ scale the signal and noise components,
respectively. The SNR at timestep $t$ is defined as
\[
\mathrm{SNR}(t)=\frac{\bar{\alpha}_t}{1-\bar{\alpha}_t}.
\]
The baseline configuration used $T=1000$ timesteps with $\beta_t$
increasing linearly from $10^{-4}$ to $0.02$. This schedule yielded
$\bar{\alpha}_T\approx 4\times10^{-5}$ and hence a nonzero terminal
SNR. We adopted three modifications from Lin
et al.~\cite{lin2024zeroterminalsnr}.

First, we enforced zero terminal SNR by rescaling
$\sqrt{\bar{\alpha}_t}$ using the following form of Algorithm~1 of Lin et al.
\begin{equation}
\sqrt{\bar{\alpha}_t}
\leftarrow
\frac{\sqrt{\bar{\alpha}_t}-\sqrt{\bar{\alpha}_T}}
     {\sqrt{\bar{\alpha}_1}-\sqrt{\bar{\alpha}_T}}
\sqrt{\bar{\alpha}_1}.
\label{eq:zero-terminal-snr}
\end{equation}
All quantities on the right-hand side refer to the original schedule.
This transformation preserves $\sqrt{\bar{\alpha}_1}$ and sets
$\sqrt{\bar{\alpha}_T}=0$.

Second, we replaced $\epsilon$-prediction with $v$-prediction
because the rescaled schedule gives $\alpha_T=\bar{\alpha}_T=0$,
making both the DDPM update in Eq.~\eqref{eq:ddpm-update} and
the dose estimate in Eq.~\eqref{eq:x0-eps} undefined at $t=T$.
The velocity target~\cite{salimans2022progressive} is defined as
\begin{equation}
\boldsymbol{v}_t
=
\sqrt{\bar{\alpha}_t}\,\boldsymbol{\epsilon}
-
\sqrt{1-\bar{\alpha}_t}\,\boldsymbol{x}_0.
\label{eq:v-target}
\end{equation}
We trained the U-Net to predict $\boldsymbol{v}_t$ by minimizing
\begin{equation}
\mathcal{L}_{v}(\theta)
=
\mathbb{E}_{t,\boldsymbol{\epsilon},(\boldsymbol{x}_0,\boldsymbol{c})}
\left[
\left\|
\boldsymbol{v}_t
-
\boldsymbol{v}_{\theta}(\boldsymbol{x}_t,t,\boldsymbol{c})
\right\|_2^2
\right],
\label{eq:v-loss}
\end{equation}
where the sampling distributions were the same as in
Eq.~\eqref{eq:ddpm-loss}.

The DDPM update in terms of the network output
$\boldsymbol{v}_\theta$ is
\begin{equation}
\boldsymbol{x}_{t-1}
=
\sqrt{\alpha_t}\,\boldsymbol{x}_t
-
\frac{\beta_t\sqrt{\bar{\alpha}_{t-1}}}
     {\sqrt{1-\bar{\alpha}_t}}
\boldsymbol{v}_\theta(\boldsymbol{x}_t,t,\boldsymbol{c})
+
\sigma_t\boldsymbol{z}.
\label{eq:ddpm-v-update}
\end{equation}
Combining Eqs.~\eqref{eq:ddpm-marginal} and~\eqref{eq:v-target}
and substituting the predicted velocity yields the estimate of the
original dose distribution at each reverse step as
\begin{equation}
\hat{\boldsymbol{x}}_0^{(t)}
=
\sqrt{\bar{\alpha}_t}\,\boldsymbol{x}_t
-
\sqrt{1-\bar{\alpha}_t}\,
\boldsymbol{v}_\theta(\boldsymbol{x}_t,t,\boldsymbol{c}).
\label{eq:x0-v}
\end{equation}
Both Eqs.~\eqref{eq:ddpm-v-update} and~\eqref{eq:x0-v} remain
well defined at zero terminal SNR. In particular, at the first
reverse step ($t=T$), Eq.~\eqref{eq:x0-v} reduces to
$\hat{\boldsymbol{x}}_0^{(T)}
=-\boldsymbol{v}_\theta(\boldsymbol{x}_T,T,\boldsymbol{c})$.

Third, we used trailing timestep spacing for inference, counting
equally spaced timesteps backward from $T$ so that sampling
started at the final timestep of the forward process.

We refer to the configurations without and with all three
modifications as the baseline and modified configurations,
respectively. Figures and tables denote these configurations
by \textit{w/o modifications} and \textit{w/ modifications}.
The modifications did not apply to the CGANs, which use no
diffusion noise schedule.

\subsection{Experimental setup}
\label{sec:experimental-setups}

We used VMAT plans for 108 patients with prostate cancer at
Hirosaki University Hospital. We split the dataset by patient,
using 100 patients for training and eight for testing.
After preprocessing, each volume consisted of 40 axial slices,
yielding 100 volumetric training pairs for the 3D models and
4,000 slice pairs for the 2D models.
For each patient, the planning CT images, RS contours, and planned
dose distribution were available in DICOM format. The dose
distribution from the physician's plan served as ground truth (GT).
Plans were generated using Eclipse. The standard PTV prescription
was 76~Gy in 38 fractions of 2~Gy. Treatments were delivered
using a Varian CLINAC-IXF linear accelerator, primarily with
10-MV photon beams.

Planning CT images were acquired at 120~kV on an Optima CT580
(GE, 106 patients) or an Aquilion Exceed LB (Canon, two patients).
The image matrix was $512\times512$ pixels, with an in-plane
pixel spacing of approximately 0.98~mm. Slice thickness was
1.25~mm except in two cases (1.0~mm). Dose grid spacing was
2.5~mm in all directions except in two cases with a through-plane
spacing of 3.0~mm.

For each patient, we spatially aligned the CT images, RS contours,
and dose distribution and cropped the volumes to the bounding box
of the body mask. We restricted the superior--inferior extent to
the dose grid, padded the shorter in-plane dimension to obtain
square slices, and assigned the CT value of air to voxels outside
the body. We resized all volumes to $128\times128\times40$ voxels.
We clipped CT intensities to $[-1000,3071]$~HU and doses to
$[0,85]$~Gy, then normalized both to $[-1,1]$. For CTRS input,
we concatenated the CT volume and eight binary RS masks along
the channel dimension.

We trained all models on NVIDIA H100 GPUs using the settings in
Table~\ref{tab:settings}. For the diffusion models, we used PyTorch,
Diffusers, and Accelerate with bfloat16 mixed precision and
AdamW~\cite{loshchilov2019adamw}. A 500-step learning rate warmup
preceded cosine decay~\cite{loshchilov2017sgdr}. To accommodate
GPU memory constraints, we accumulated gradients over eight steps
for the 3D diffusion models, matching the effective batch size
of eight used in 2D. We trained the CGANs using Chainer~\cite{tokui2019chainer} and
Adam~\cite{kingma2015adam}. We selected the number of epochs
for each architecture based on convergence of the training loss.

For inference, all diffusion models used 1000 DDPM sampling steps
with the random seed fixed at 42. Training times represent
wall-clock times, including data loading and saving intermediate
samples. 

\begin{table}[!htbp]
\caption{Model characteristics, training settings, and computation times}
\label{tab:settings}
\centering
\normalsize
\setlength{\tabcolsep}{10pt}
\renewcommand{\arraystretch}{1.2}
\begin{tabular}{lccc}
\toprule
Setting & 3DCGAN & 2DDiff & 3DDiff \\
\midrule
\shortstack[l]{Conditioning channels\\(CT / CTRS)}
    & 1 / 9 & 1 / 9 & 1 / 9 \\
Number of parameters
    & $\approx$153 M & $\approx$110 M & $\approx$310 M \\
Optimizer
    & Adam & AdamW & AdamW \\
Learning rate
    & $10^{-4}$ & $10^{-4}$ & $10^{-4}$ \\
Learning rate decay
    & linear & cosine & cosine \\
Epochs
    & 50 & 500 & 1000 \\
Batch size
    & 1 & 8 & 1 \\
Gradient accumulation steps
    & none & none & 8 \\
Gradient norm limit
    & none & 1.0 & 0.5 \\
Training time (h), CT / CTRS
    & 2.8 / 2.8 & 5.3 / 5.7 & 6.9 / 7.0 \\
Inference time per case
    & 0.28~s & 12~s & 2.2~min \\
\botrule
\end{tabular}
\end{table}

\subsection{Evaluation}
\label{sec:evaluation}

For each test case, we evaluated the predicted dose distribution
against the GT over the set of voxels $M$ inside the body mask. Let $d_i$ and $\hat{d}_i$
denote the GT and predicted doses at voxel $i$, respectively.
We calculated the mean squared error (MSE) in $\mathrm{Gy}^2$
and the peak signal-to-noise ratio (PSNR) in dB as
\begin{equation}
\mathrm{MSE}
=
\frac{1}{|M|}
\sum_{i\in M}
\left(d_i-\hat{d}_i\right)^2,
\label{eq:dose-mse}
\end{equation}
\begin{equation}
\mathrm{PSNR}
=
10\log_{10}
\left(
\frac{L^2}{\mathrm{MSE}}
\right),
\label{eq:dose-psnr}
\end{equation}
where $L$ is the difference between the maximum and minimum doses
in the GT volume for that case.

We averaged the local structural similarity index
(SSIM)~\cite{wang2004ssim} over $M$ using
\begin{equation}
\mathrm{SSIM}
=
\frac{1}{|M|}
\sum_{i\in M}
\frac{
\left(2\mu_{d,i}\mu_{\hat{d},i}+c_1\right)
\left(2\sigma_{d\hat{d},i}+c_2\right)
}{
\left(\mu_{d,i}^2+\mu_{\hat{d},i}^2+c_1\right)
\left(\sigma_{d,i}^2+\sigma_{\hat{d},i}^2+c_2\right)
},
\label{eq:dose-ssim}
\end{equation}
where $\mu$, $\sigma^2$, and $\sigma_{d\hat{d},i}$ denote the
local means, variances, and covariance, respectively, computed
with a uniform $7\times7\times7$ voxel window centered at $i$.
We set $c_1=(0.01L)^2$ and $c_2=(0.03L)^2$.

For dose--volume histogram (DVH) analysis, we evaluated
$D_{\max}$ and $D_{\mathrm{mean}}$ for the PTV, bladder, rectum,
each femur, and body. Additional metrics were $D_{95}$, $D_{50}$,
and $D_{\min}$ for the PTV and $V_{50}$, $V_{60}$, and $V_{70}$
for the bladder and rectum. Here, $D_x$ denotes the minimum dose
received by $x\%$ of the structure's volume and $V_x$ the percentage of
its volume receiving at least $x\,\mathrm{Gy}$.
For each metric $m$, we averaged the absolute differences between
the GT and predicted values ($m_i$ and $\hat{m}_i$) across
$N=8$ test cases to obtain the mean absolute error
\begin{equation}
E_m
=
\frac{1}{N}
\sum_{i=1}^{N}
\left|m_i-\hat{m}_i\right|.
\label{eq:dvh-mae}
\end{equation}

Of the various definitions of the conformity index (CI), we chose
one based on PTV coverage. We defined the homogeneity index (HI)
according to ICRU Report~83~\cite{icru2010report83}.
We calculated these indices as
\begin{equation}
\mathrm{CI}
=
\frac{V_{\mathrm{PTV},95\%}}{V_{\mathrm{PTV}}},
\qquad
\mathrm{HI}
=
\frac{D_2-D_{98}}{D_{50}},
\label{eq:ci-hi}
\end{equation}
where $V_{\mathrm{PTV},95\%}$ is the absolute PTV volume receiving
at least 95\% of the prescribed dose and $V_{\mathrm{PTV}}$ is
the total PTV volume.

\section{Results}
\label{sec:results}

\begin{figure}[!t]
    \centering
    \includegraphics[width=\linewidth]{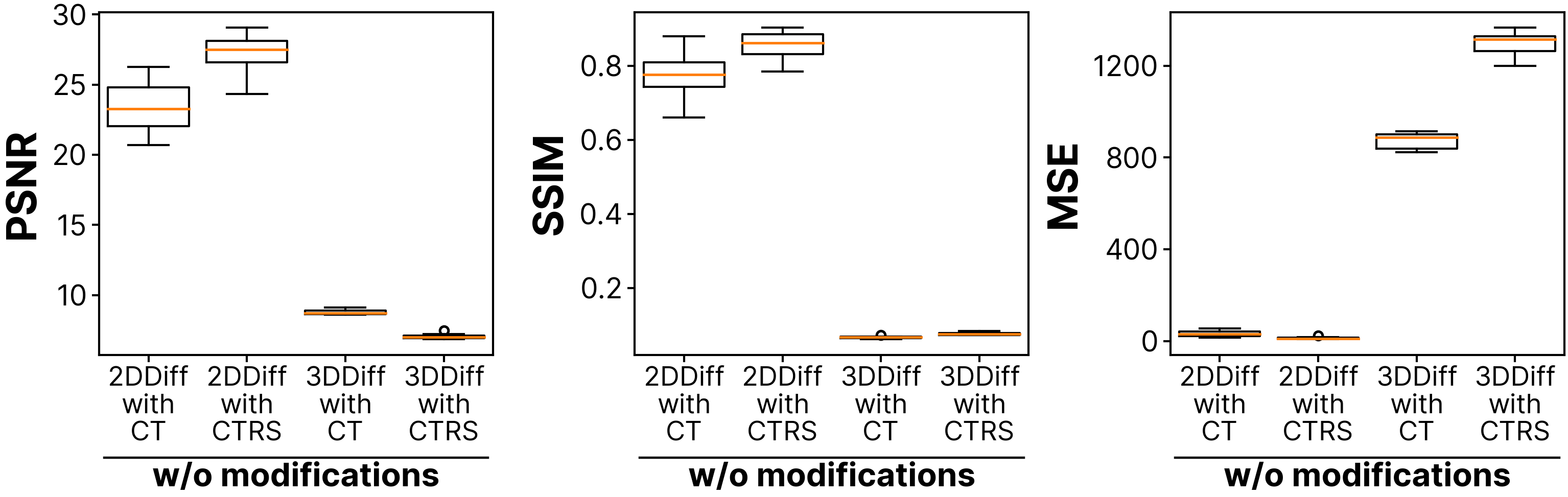}
    \caption{Box plots of PSNR, SSIM, and MSE across the eight
    test cases for the four baseline diffusion models
    (\textit{w/o modifications}).}
    \label{Fig: 3}
\end{figure}

\subsection{Performance of the baseline diffusion models}
\label{sec:results-without-zero-terminal-snr}

Figure~\ref{Fig: 3} shows the image quality metrics for the
baseline diffusion models.
For both CT and CTRS inputs, the 3D diffusion models exhibited
markedly lower PSNR and SSIM and higher MSE than the 2D
diffusion models.
Specifically, the 2D diffusion models achieved mean PSNR
values of 23.45 and 27.19~dB for CT and CTRS inputs,
respectively, whereas the 3D diffusion models achieved
only 8.77 and 7.06~dB, respectively.
We subsequently evaluated whether the three modifications
described in Section~\ref{sec:noise-schedule} could improve
the prediction accuracy of the 3D diffusion models.

\subsection{Effects of the modifications and comparison with 3D CGANs}
\label{sec:results-accuracy-comparison}

We compared the baseline and modified diffusion models
and included the 3D CGAN models as references.

\subsubsection{Visual evaluation of dose distributions and image quality metrics}
\label{sec:results-image-quality}

\begin{figure}[!t]
    \centering
    \begin{minipage}{1.0\hsize}
    \includegraphics[width=1.0\linewidth]{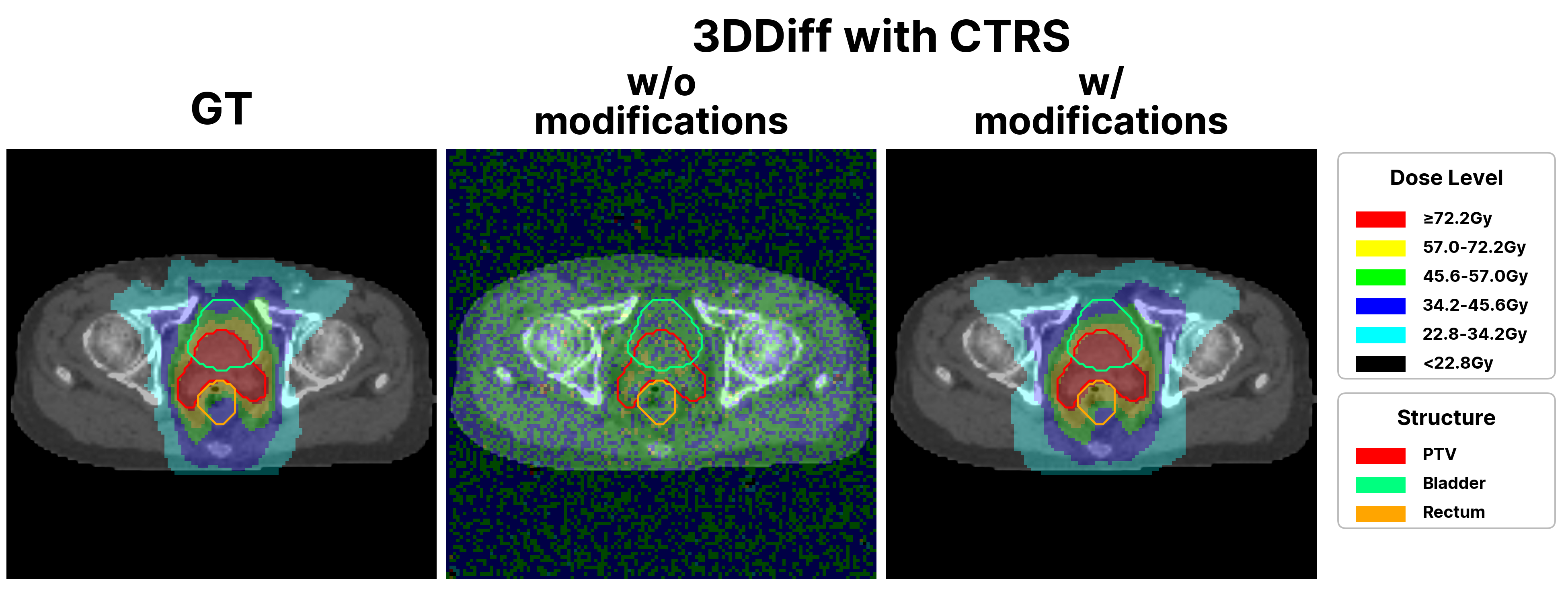}
     \caption{Ground-truth and predicted dose distributions on the
    same axial slice. Predictions were obtained using 3DDiff with
    CTRS in the baseline (\textit{w/o modifications}) and modified
    (\textit{w/ modifications}) configurations.}
    \label{Fig: 5}
    \end{minipage}
\end{figure}

Figure~\ref{Fig: 5} shows representative dose distributions
predicted by the baseline and modified 3DDiff models with CTRS.
While the baseline model produced severely degraded dose
distributions, the modified model showed close agreement
with the GT, with adequate coverage of the PTV by the
prescribed dose and sparing of surrounding OARs, including
the rectum, bladder, and femoral heads.

Table~\ref{tab:ImageQualityMetrics} summarizes the image
quality metrics for all six models, including both
configurations of the diffusion models.
The modifications yielded modest improvements in the 2D
diffusion models, increasing the mean PSNR from 23.45 to
24.89~dB with CT and from 27.19 to 27.88~dB with CTRS.
In contrast, the corresponding improvements in the 3D
diffusion models were substantial, with the mean PSNR
increasing from 8.77 to 26.61~dB with CT and from 7.06
to 28.61~dB with CTRS.
Similar trends were observed for SSIM and MSE.
Except for the baseline 3D diffusion models, CTRS generally
yielded better image quality than CT alone.
Among all models evaluated, the modified 3DDiff with CTRS
achieved the highest mean PSNR and SSIM and the lowest
mean MSE.

\begin{table}[!htbp]
\centering
\caption{Image quality metrics (mean $\pm$ standard deviation
across the eight test cases). Bold values indicate the best
mean performance for each metric. The baseline and modified
configurations are denoted by w/o and w/, respectively.
The modifications do not apply to CGANs (--).}
\label{tab:ImageQualityMetrics}
\begin{tabular}{llccc}
\toprule
Model & \shortstack[l]{Modifications } & PSNR (dB) & SSIM & MSE (Gy$^2$) \\
\midrule
3DCGAN with CT & -- & $26.74\pm1.65$ & $0.870\pm0.041$ & $15.20\pm7.40$ \\
3DCGAN with CTRS & -- & $27.89\pm1.72$ & $0.870\pm0.040$ & $11.89\pm6.96$ \\
\midrule
2DDiff with CT & w/o & $23.45\pm1.87$ & $0.775\pm0.068$ & $32.54\pm13.28$ \\
2DDiff with CT & w/ & $24.89\pm2.19$ & $0.806\pm0.063$ & $24.07\pm11.29$ \\
2DDiff with CTRS & w/o & $27.19\pm1.45$ & $0.854\pm0.039$ & $13.36\pm5.05$ \\
2DDiff with CTRS & w/ & $27.88\pm1.29$ & $0.869\pm0.031$ & $11.34\pm4.54$ \\
\midrule
3DDiff with CT & w/o & $8.77\pm0.17$ & $0.067\pm0.003$ & $873.79\pm33.33$ \\
3DDiff with CT & w/ & $26.61\pm1.50$ & $0.866\pm0.039$ & $15.35\pm6.24$ \\
3DDiff with CTRS & w/o & $7.06\pm0.19$ & $0.077\pm0.004$ & $1297.29\pm51.24$ \\
3DDiff with CTRS & w/ & $\mathbf{28.61\pm1.28}$ & $\mathbf{0.882\pm0.029}$ & $\mathbf{9.50\pm3.14}$ \\
\botrule
\end{tabular}
\end{table}

\subsubsection{DVH curves and metrics}
\label{sec:results-representative-case}

\begin{figure}[!t]
    \centering
    \begin{minipage}{1.0\hsize}
    \includegraphics[width=1.0\linewidth]{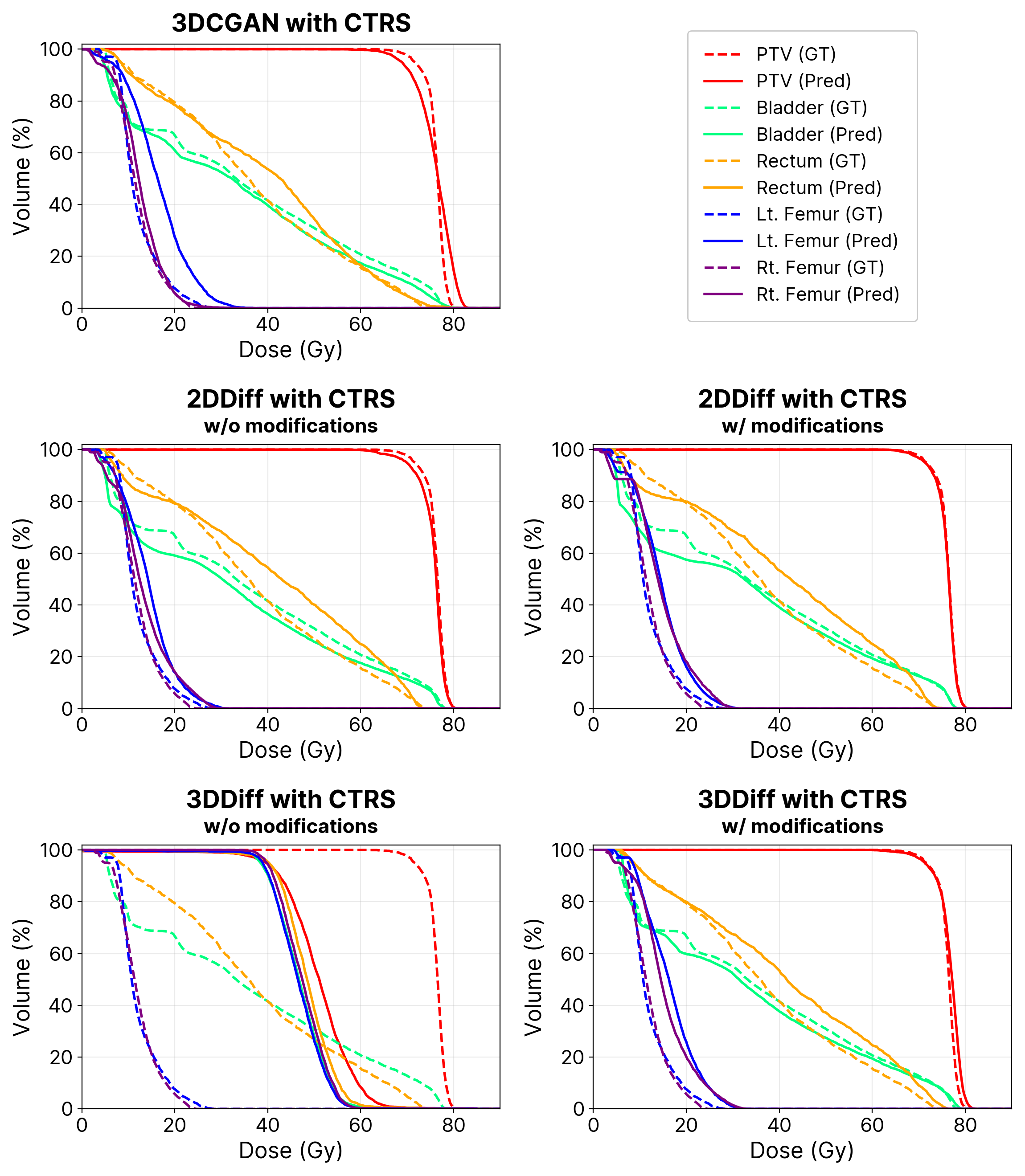}
     \caption{DVH curves for the PTV, bladder, rectum, and bilateral
    femurs in a representative test case. Dashed and solid lines
    represent the ground truth and predicted dose distributions,
    respectively.}
    \label{Fig: 6}
    \end{minipage}
\end{figure}

Figure~\ref{Fig: 6} shows the DVH curves for a representative
test case. The 3DCGAN prediction showed lower PTV coverage
than the GT and excessive doses in part of the PTV, suggesting
the presence of hot spots. For the 2D diffusion models, the
modified configuration improved PTV coverage, although the
overall changes in the DVH curves were modest.
For 3DDiff with CTRS, the baseline DVH curves deviated markedly
from the GT for all structures. The modified configuration
yielded much closer agreement with the GT, consistent with the
substantial improvements in the image quality metrics for the
3D diffusion models shown in Table~\ref{tab:ImageQualityMetrics}.

\begin{figure}[!t]
    \centering
    \begin{minipage}{1.0\hsize}
    \includegraphics[width=1.0\linewidth]{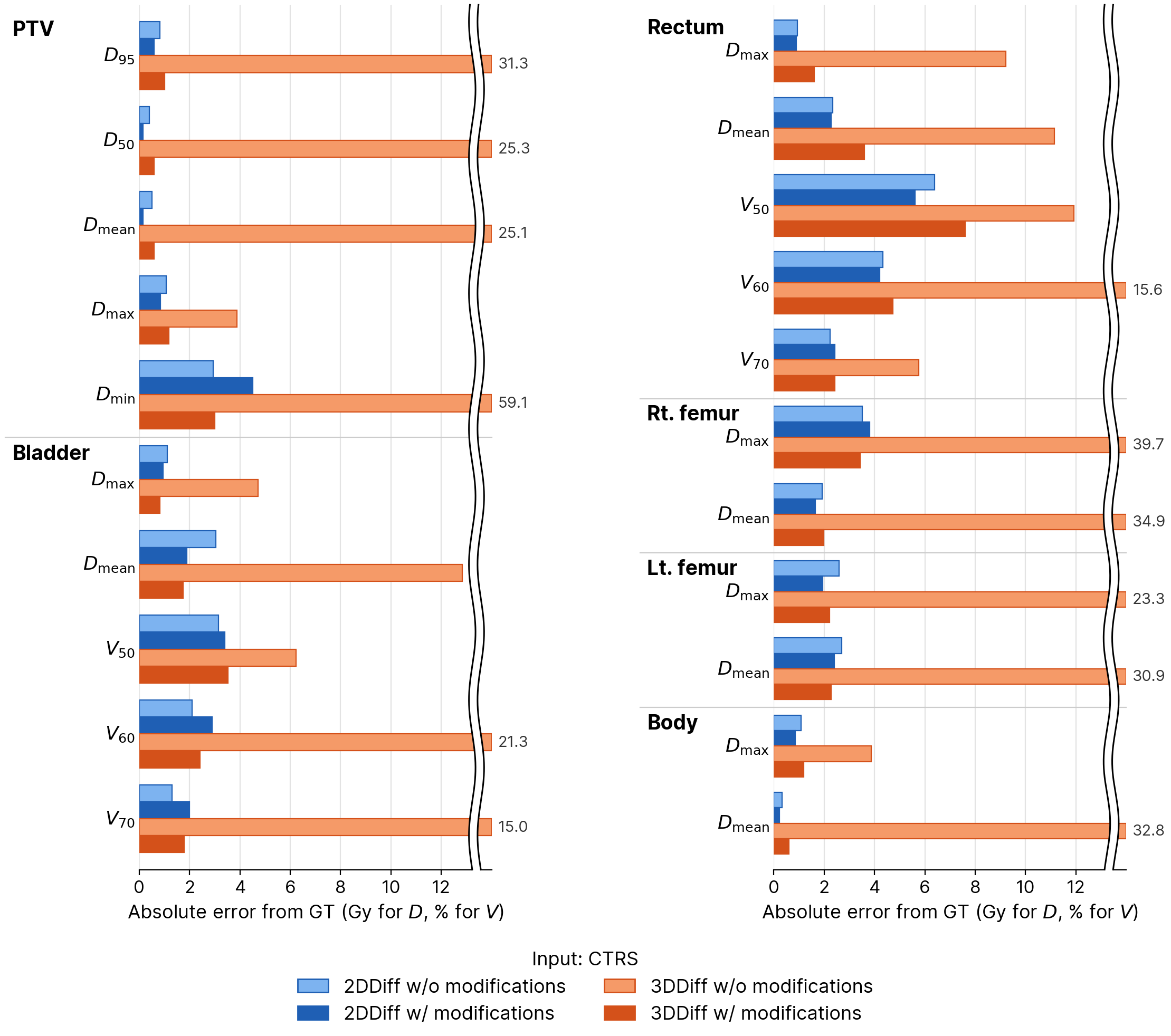}
     \caption{Mean absolute errors in DVH metrics across eight test
    cases for 2DDiff and 3DDiff with CTRS input. The labels w/o
    and w/ denote the baseline and modified configurations,
    respectively. Errors are expressed in Gy for $D$ metrics and
    in percentage points for $V$ metrics. Values are shown for
    bars extending beyond the axis break.}
    \label{Fig: 7}
    \end{minipage}
\end{figure}

Figure~\ref{Fig: 7} compares the mean absolute errors in the DVH
metrics between the baseline and modified configurations of
2DDiff and 3DDiff with CTRS input.
For 2DDiff, improvements were limited, and errors increased for
some metrics. For 3DDiff, the modified configuration substantially
reduced errors across all metrics shown for the PTV and normal tissues.

\begin{figure}[!t]
    \centering
    \begin{minipage}{1.0\hsize}
    \includegraphics[width=1.0\linewidth]{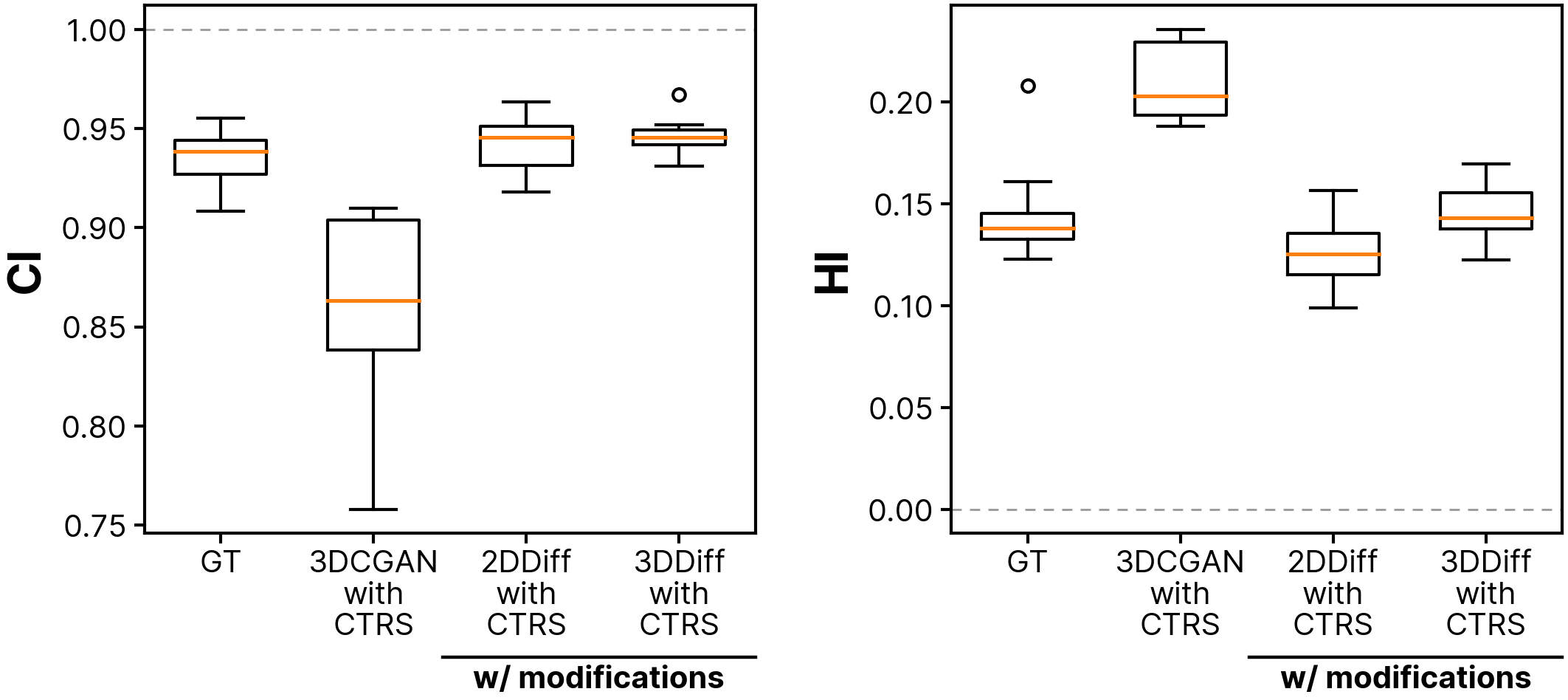}
     \caption{Box plots of the conformity index (CI) and homogeneity
    index (HI) for the PTV across eight test cases. The GT is
    compared with predictions from 3DCGAN, 2DDiff, and 3DDiff,
    all with CTRS input. Both diffusion models used the modified
    configuration (\textit{w/ modifications}). CI values closer
    to 1 and HI values closer to 0 are more favorable.}
    \label{Fig: 8}
    \end{minipage}
\end{figure}

Figure~\ref{Fig: 8} shows the distributions of CI and HI for the
PTV across the eight test cases. With CTRS input, both modified
diffusion models yielded CI and HI values close to those of the GT.
In contrast, 3DCGAN with CTRS yielded substantially lower CI
and higher HI values than the GT, indicating lower target
coverage and less homogeneous dose distributions within the PTV.
Even with limited training data, the modified 3D diffusion model
with CTRS input closely reproduced the target coverage and dose
homogeneity of the GT.

\subsection{Ablation study of zero terminal SNR and $v$-prediction}
\label{sec:ablation}

Among the three modifications, trailing timestep spacing
only affects the selection of timesteps during inference
and had little impact on prediction accuracy in our experiments.
We therefore focused on the contributions of zero terminal SNR
and $v$-prediction.
For both 2DDiff and 3DDiff with CTRS, we compared three
configurations: the baseline, $v$-prediction alone, and
$v$-prediction combined with zero terminal SNR.

Table~\ref{tab:ablation} summarizes the results.
For 3DDiff, $v$-prediction alone substantially improved
prediction accuracy, increasing the mean PSNR from 7.06
to 27.76~dB and the mean SSIM from 0.08 to 0.84.
Enforcing zero terminal SNR further improved all three
metrics, yielding a PSNR of 28.61~dB, an SSIM of 0.88,
and an MSE of 9.50~Gy$^2$.
These results indicate that $v$-prediction accounted for
most of the improvement in 3DDiff, with zero terminal SNR
providing an additional benefit.
For 2DDiff, both modifications yielded relatively modest
improvements.

\begin{figure}[!t]
    \centering
    \begin{minipage}{1.0\hsize}
    \includegraphics[width=1.0\linewidth]{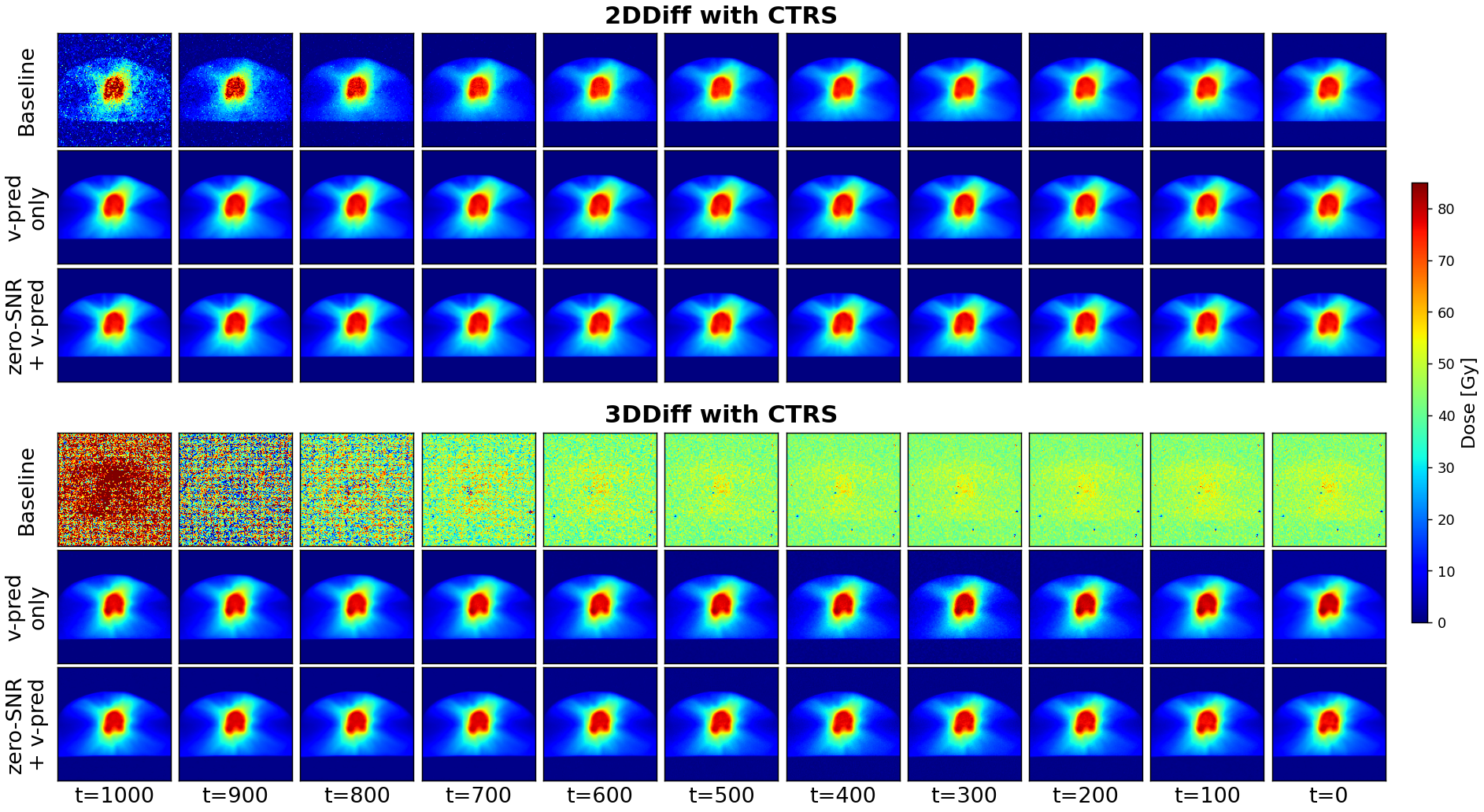}
     \caption{Estimates of the original dose distribution
    $\hat{\boldsymbol{x}}_0^{(t)}$ at selected timesteps
    during reverse diffusion for a representative test case.
    The upper and lower panels show the results of 2DDiff
    and 3DDiff with CTRS, respectively.
    For each model, the rows correspond to the baseline
    ($\epsilon$-prediction), $v$-prediction alone, and
    $v$-prediction combined with zero terminal SNR.
    Reverse diffusion proceeds from left ($t=T=1000$)
    to right ($t=0$).
    The rightmost column shows the final predicted
    dose distributions.}
    \label{Fig: 9}
    \end{minipage}
\end{figure}

To further investigate these differences, we examined
the estimated original dose distribution
$\hat{\boldsymbol{x}}_0^{(t)}$
at each timestep during reverse diffusion, calculated
using Eqs.~\eqref{eq:x0-eps} and~\eqref{eq:x0-v}.
Figure~\ref{Fig: 9} shows the estimates at selected
timesteps for a representative test case.
Even at large $t$ (low SNR), the baseline 2DDiff
partially reproduced the spatial features of the dose
distribution, which became progressively clearer as
reverse diffusion proceeded.
In contrast, the baseline 3DDiff failed to recover
the dose distribution at large $t$, and this failure
persisted throughout the reverse process.
With $v$-prediction, both models produced reasonable
estimates of the dose distribution from the very
beginning of reverse diffusion ($t=T$), even without
enforcing zero terminal SNR.

\begin{table}[!htbp]
\centering
\caption{Ablation study of zero terminal SNR and
$v$-prediction for 2DDiff and 3DDiff with CTRS.
Values are presented as the mean $\pm$ standard deviation
across the eight test cases.}
\label{tab:ablation}
\begin{tabular}{llccc}
\toprule
Model & Configuration & PSNR (dB) & SSIM & MSE (Gy$^2$) \\
\midrule
2DDiff
& Baseline
& $27.19\pm1.45$
& $0.85\pm0.04$
& $13.36\pm5.05$ \\

& $v$-prediction only
& $27.71\pm1.34$
& $0.87\pm0.03$
& $11.83\pm4.85$ \\

& Zero terminal SNR + $v$-prediction
& $27.88\pm1.29$
& $0.87\pm0.03$
& $11.34\pm4.54$ \\
\midrule
3DDiff
& Baseline
& $7.06\pm0.19$
& $0.08\pm0.00$
& $1297.29\pm51.24$ \\

& $v$-prediction only
& $27.76\pm1.11$
& $0.84\pm0.03$
& $11.43\pm3.27$ \\

& Zero terminal SNR + $v$-prediction
& $28.61\pm1.28$
& $0.88\pm0.03$
& $9.50\pm3.14$ \\
\botrule
\end{tabular}
\end{table}

\section{Discussion}
\label{sec:discussion}

\subsection{Effects of zero terminal SNR and $v$-prediction on 3D diffusion models}
\label{sec:discussion-zero-terminal-snr}

In this study, we investigated the feasibility of training
conditional 3D diffusion models with limited data for dose
prediction in VMAT.
However, the baseline 3D diffusion models largely failed
to reproduce the spatial characteristics of the
ground-truth dose distributions.

The severe degradation in prediction accuracy may be
partly attributable to the limited amount of training
data relative to model capacity.
The 3D diffusion model had approximately 2.8 times as many
trainable parameters as the 2D diffusion model
(Table~\ref{tab:settings}), while the number of training
pairs decreased from 4,000 slice pairs to 100 volume pairs,
both derived from the same 100 patients.
Although increasing the size of the training dataset may
alleviate this issue, collecting large medical datasets
is often challenging.

Importantly, the modifications substantially improved
the prediction accuracy of the 3D diffusion models without
increasing the amount of training data, whereas their
effects on the 2D diffusion models were modest.
The ablation study revealed that $v$-prediction accounted
for most of this improvement, with zero terminal SNR
providing an additional benefit.

The effectiveness of $v$-prediction may be explained by
the difference in training targets at large $t$ (low SNRs).
In this regime, Eq.~\eqref{eq:ddpm-marginal} gives
$\boldsymbol{x}_t \approx \boldsymbol{\epsilon}$.
Consequently, in $\epsilon$-prediction, the network can
achieve a small training loss by approximately reproducing
its noisy input, with little need to exploit the
conditioning information $\boldsymbol{c}$.
Furthermore, even small errors in noise prediction can
lead to large errors in $\hat{\boldsymbol{x}}_0^{(t)}$
because $\sqrt{\bar{\alpha}_t}$ in the denominator of
Eq.~\eqref{eq:x0-eps} becomes small.
These factors may explain the failure of the baseline
3D diffusion model to estimate the dose distribution
during the early stages of reverse diffusion
(Fig.~\ref{Fig: 9}).
The limited number of training pairs relative to model
capacity may have made the 3D diffusion model more
susceptible to this difficulty than the 2D diffusion model.

In contrast, in the same low-SNR regime,
Eq.~\eqref{eq:v-target} gives
$\boldsymbol{v}_t \approx -\boldsymbol{x}_0$.
Because $\boldsymbol{x}_t$ contains little information
about the original dose distribution, accurate
$v$-prediction requires the network to infer the dose
distribution primarily from $\boldsymbol{c}$.
This may facilitate learning the relationship between
patient anatomy and dose distribution even at low SNRs.
This interpretation is consistent with the dose estimates
obtained from the beginning of reverse diffusion with
$v$-prediction (Fig.~\ref{Fig: 9}).

The additional improvement achieved by enforcing zero
terminal SNR may be attributed to the elimination of
the mismatch between training and inference described
by Lin et al.~\cite{lin2024zeroterminalsnr}.
Under the original noise schedule, a small amount of
the dose signal remains in $\boldsymbol{x}_T$ during
training, whereas inference starts from pure Gaussian
noise.
Enforcing zero terminal SNR eliminates this residual
signal, ensuring consistency between training and
inference at $t=T$.

\subsection{Comparison with prior work}
\label{sec:discussion-prior-work}

Previous studies of 3D diffusion-based dose prediction
have used substantially larger datasets.
ADDiff-Dose~\cite{xie2025addiffdose} used approximately
2,900 cases for training and internal validation and
450 for external testing.
DiffKT3D~\cite{wang2026diffkt3d} used more than 9,000
treatment plans and leveraged a pretrained video diffusion
model.
Both approaches performed diffusion in a VAE-based latent
space.

In contrast, we focused on dose prediction with limited
training data, training a conditional 3D diffusion model
from scratch directly in voxel space using only 100 cases.
Our findings highlight the importance of prediction
parameterization and noise scheduling under such
data limitations.
Direct numerical comparisons were not made because of
differences in datasets and evaluation metrics.

\subsection{Practical implications and limitations}
\label{sec:discussion-practical-implications}

The ability to train 3D diffusion models with limited data
may facilitate their application to radiotherapy dose
prediction in clinical settings where large datasets are
difficult to obtain.
This may be particularly beneficial for rare cancers and
treatment sites with relatively few clinical cases.
Similar situations arise when new irradiation techniques
are introduced or treatment planning protocols are revised,
as few treatment plans reflecting these changes may
initially be available.

This study has several limitations.
First, the small test set of eight patients limits the
precision of our performance estimates.
Second, all data were obtained from a single institution
and were limited to prostate VMAT.
Further validation using larger, multicenter datasets
covering different treatment sites is warranted.
Finally, the effect of training dataset size on prediction
accuracy was not systematically investigated.
Future studies should examine how the benefits of
$v$-prediction and zero terminal SNR vary with the
amount of training data.

\section{Conclusions}
\label{sec:conclusions}

We investigated the impact of zero terminal SNR and
$v$-prediction on conditional 3D diffusion models trained
from scratch using 100 patients for dose prediction in
prostate VMAT.
The baseline 3D diffusion models exhibited severely degraded
prediction accuracy.
The ablation study revealed that $v$-prediction accounted
for most of the improvement, with zero terminal SNR
providing an additional benefit.
In particular, $v$-prediction enabled accurate estimation
of the dose distribution even at the early stages of
reverse diffusion, where the SNR was low.
The effects of these modifications were less pronounced
in the 2D diffusion models.

Among the evaluated models, the modified 3DDiff with CTRS
achieved the highest mean PSNR ($28.61\,\mathrm{dB}$)
and SSIM ($0.882$) and the lowest mean MSE
($9.50\,\mathrm{Gy}^2$).
The modifications also substantially reduced DVH errors,
although 2DDiff yielded lower errors for some metrics.

These findings demonstrate the feasibility of training
voxel-space 3D diffusion models with limited data and
highlight the importance of prediction parameterization
and noise scheduling for radiotherapy dose prediction.

\vspace{\baselineskip}

\bmhead{Acknowledgements}

This research used the computational resources of Pegasus provided by the Multidisciplinary Cooperative Research Program at the Center for Computational Sciences, University of Tsukuba, Japan.

\bmhead{Funding}

SO was partially supported by the JSPS Grant-in-Aid for Scientific Research (C), 25K15317.
This work was supported by JSPS Program for Forming Japan’s Peak Research
Universities (J-PEAKS) Grant Number JPJS00420240013.

\bmhead{Data availability}

The datasets used in this study are not publicly available due to patient confidentiality and institutional policies. 


\bmhead{Conflict of interest}

The authors declare no conflicts of interest.

\bmhead{Ethical approval}

This study was approved by the Institutional Review Board of Hirosaki University Hospital (No. 2024-042), and
the requirement for informed consent was waived.

\bibliography{references}

\end{document}